\documentclass[%
 10pt,
 twocolumn,
 a4paper,
 superscriptaddress,
 amsmath,amssymb,
 aps,
]{revtex4-2}

\usepackage[T1]{fontenc}
\usepackage[utf8]{inputenc}
\usepackage[english]{babel}

\usepackage{graphicx}
\usepackage{dcolumn}
\usepackage{bm}
\usepackage[colorlinks=true, allcolors=blue]{hyperref}

\usepackage[top=2cm, bottom=2cm, left=1.5cm, right=1.5cm]{geometry}

\usepackage{unicode-math-input}
\usepackage{mathrsfs}
\usepackage{svg}

\DeclareMathOperator{\erf}{erf}

\let\div\relax
\DeclareMathOperator{\div}{div}

\newcommand{\dd}{\operatorname{d\!}{}}
\newcommand{\tf}{\tilde{f}}

\newcommand{\V}[1]{\mathbf{#1}}
\newcommand{\Vr}{\V r}
\newcommand{\Vk}{\V k}

\usepackage{titlesec}
\renewcommand{\thesection}{\arabic{section}}
\renewcommand{\thesubsection}{\thesection.\arabic{subsection}}

\titleformat{\section}{\large\bfseries}{\thesection.}{1em}{}
\titleformat{\subsection}{\bfseries}{\thesubsection}{1em}{}

\makeatletter
\renewcommand{\p@subsection}{}
\renewcommand{\p@subsubsection}{}
\makeatother

\begin{document}

\title{Electron self-interaction potential near an interface with dielectric contrast}

\author{S.S. Zamolotskikh}
\affiliation{Ioffe Institute, Russian Academy of Sciences, St. Petersburg, Russia}
\affiliation{St. Petersburg State University, St. Petersburg, Russia}
\author{Y.M. Beltukov}
\email{yaroslav.beltukov@mail.ioffe.ru}
\affiliation{Ioffe Institute, Russian Academy of Sciences, St. Petersburg, Russia}
\author{A.V. Rodina}
\affiliation{Ioffe Institute, Russian Academy of Sciences, St. Petersburg, Russia}

\makeatletter
\def\Dated@name{{}}
\def\andname{\!\!}
\makeatother


\begin{abstract}
An electron located near a heterointerface with a discontinuity in the
dielectric permittivity experiences an additional polarization interaction, which at
large distances is described by the classical image potential. A formal
extension of this continuum result to atomic distances, however, leads to
an unphysical singularity of the self-interaction potential. In this work,
a microscopic model of spatially nonlocal polarization is proposed, in which
the medium is represented by a lattice of localized polarizable elements
with a finite spatial extent of the charge density. For a homogeneous medium,
an analytical expression for the nonlocal dielectric permittivity is obtained,
whereas for systems with planar and spherical boundaries the induced-charge
distribution and the electron self-interaction potential are calculated
numerically. It is shown that far from the interface the results approach the
macroscopic image potentials, whereas at distances of the order of the
microscopic nonlocality scale $\sigma$ the self-interaction potential remains
finite. Thus, the bulk values of the dielectric permittivity determine the
long-range asymptotics, while the short-range behavior depends on the spatial
structure of the polarization response. On the basis of the calculated
self-interaction-potential profile, the surface parameter $W$ entering the
effective boundary conditions for the envelope function is determined, and
the characteristic width of the interface region is shown to be of the order
of $\sigma$. The obtained self-interaction potential can be regarded as a
model local description of the polarization part of the interface-induced
electron self-energy.

\end{abstract}

\maketitle

\section{Introduction}

Interfaces between materials with different dielectric permittivities occur
in many semiconductor nanostructures and heterostructures, including quantum
wells and quantum dots, core--shell structures, as well as
semiconductor/dielectric and semiconductor/vacuum systems. The difference in
the dielectric response of the materials on the two sides of the interface
changes the electric field produced by charge carriers. The resulting effect
of dielectric contrast manifests itself both in a modification of the Coulomb
interaction between carriers and in a modification of their single-particle
energies. In particular, the inhomogeneity of the dielectric response gives
rise to an additional polarization contribution to the single-particle energy
of a carrier, described by the self-interaction potential~\cite{
    Rodina-effect-dielectric-confinement-2016}.
In semiconductor nanostructures whose dielectric permittivity exceeds that of
the surrounding medium, dielectric contrast provides additional confinement of
carriers inside the structure and enhances the Coulomb interaction between
them. This effect is commonly referred to as \textit{dielectric confinement}
~\cite{
    Rodina-effect-dielectric-confinement-2016,
    Keldysh-coulomb-interaction-thin-1979,
    Takagahara-biexciton-states-semiconductor-1989}.
Dielectric confinement can substantially modify the single-particle levels,
as well as the energies and wave functions of excitonic states~\cite{
    Keldysh-excitons-semiconductor-dielectric-1997,
    Takagahara-effects-dielectric-confinement-1993,
    Muljarov-excitons-selforganized-semiconductor-1995}.

In the local macroscopic approximation, each medium is characterized by a
constant dielectric permittivity, while its variation at the interface is
described by a step-like profile $\varepsilon(\mathbf r)$. For a planar
interface, the carrier self-interaction potential is determined by the method
of images and has a Coulomb dependence on the distance from the interface,
$U_{\rm self}(z)\sim 1/z$. In the medium with the larger dielectric
permittivity it corresponds to repulsion of the carrier from the interface,
whereas in the medium with the smaller dielectric permittivity it corresponds
to attraction to the interface~\cite{
    Keldysh-excitons-semiconductor-dielectric-1997,
    Huang-internal-image-potential-1993}.
A formal continuation of this macroscopic result all the way to the interface
leads to a divergence of the self-interaction potential. If the carrier wave
function does not vanish at the interface, this singularity already causes the
first-order perturbative correction to the energy to diverge. Therefore, the
behavior of the self-interaction potential at atomic distances from the
interface becomes essential.

At such distances, spatial dispersion of the dielectric response must be
taken into account. In a homogeneous infinite medium it is described by the
dependence of the dielectric permittivity on the wave vector
$\varepsilon(\V k)$, whereas in the presence of an interface the dielectric
response is generally specified by a two-point kernel in coordinate space
$\varepsilon(\V r_1, \V r_2)$~\cite{
    Ortuno-realspace-dielectric-response-1979,
    Bechstedt-inverse-dielectric-function-1983}.
Nonlocal screening models show that spatial dispersion substantially modifies
the image potential at short distances and can make it finite directly at the
surface~\cite{
    Inkson-electrostatic-image-potential-1971,
    Kornyshev-image-potential-dielectric-1977,
    Kornyshev-model-nonlocal-electrostatics-1978,
    Gabovich-influence-semiconductor-dielectric-1982}.
However, the bulk function $\varepsilon(\mathbf k)$ by itself does not
determine the response of a bounded medium: to construct the surface response,
one must additionally specify how the bulk susceptibility changes or is
terminated near the boundary~\cite{
    Ball-dielectric-response-surfaces-1982,
    Bardyszewski-screening-point-charge-1986,
    Cinal-dependence-surface-screening-1987}.

Another way to remove the singularity is to replace a sharp dielectric
interface by a transition region of finite width. Within local electrostatics,
it has been shown that for a sufficiently smooth variation of the dielectric
permittivity the image potential remains finite~\cite{
    Buff-electrostatics-diffuse-anisotropic-1969,
    Stern-image-potential-gradual-1978,
    Xue-coulomb-greens-function-2013}.
Similar models have also been used for semiconductor nanostructures, where the
smoothing was introduced either directly into the single-particle potential or
through a finite transition region in the dielectric-permittivity
profile~\cite{
    Muljarov-excitons-selforganized-semiconductor-1995,
    Bolcatto-selfpolarization-energies-semiconductor-2000}.
Such models remove the divergence but require additional interface
characteristics to be specified, primarily the width and shape of the
transition region, which are not determined by the bulk values
$\varepsilon_1$ and $\varepsilon_2$.

A more detailed description of the dielectric response of a surface can be
obtained directly from the microscopic electronic structure of a bounded
system. Such approaches make it possible to account for the inhomogeneity of
screening on the atomic scale and for local surface features~\cite{
    Wu-microscopic-theory-surface-1977,
    Sheka-dielektricheskoe-ekranirovanie-elektrostaticheskaya-1983ru}.
Atomistic calculations show that the transition of dielectric properties
between contacting materials takes place within a few atomic layers and
depends on the local bonding structure at the interface~\cite{
    Giustino-dielectric-discontinuity-interfaces-2003,
    Giustino-theory-atomicscale-dielectric-2005,
    Shi-atomicscale-dielectric-permittivity-2006}.
For nanostructures, microscopic screening and the corresponding self-energy
corrections have also been calculated within self-consistent atomistic
approaches and tight-binding methods~\cite{
    Lannoo-screening-semiconductor-nanocrystallites-1995,
    Wang-motifbased-polarization-model-2007,
    Trani-tightbinding-formulation-dielectric-2007}.
These methods make it possible to relate the dielectric response to the
specific atomic and electronic structure of an interface, but the resulting
description becomes substantially more material-dependent and sensitive to the
microscopic interface structure.

The most complete description of the influence of an interface on the
single-particle spectrum can be obtained within many-body perturbation theory,
most notably in the $GW$ approximation~\cite{
    Charlesworth-firstprinciples-calculations-manybody-1993,
    White-dynamic-image-potential-1998,
    Arita-imagepotential-bandgap-narrowing-2001,
    Li-gw-investigation-interfaceinduced-2009}.
In this approach, the image effect appears as part of the interface-induced
change in the screened Coulomb interaction and the corresponding electron
self-energy. In general, the self-energy is nonlocal and energy dependent, and
its calculation requires information on the electronic structure of the
specific system. In the static limit, the polarization part of this correction
can be related to the electrostatic interaction of the carrier with the charge
induced by it~\cite{
    Lannoo-screening-semiconductor-nanocrystallites-1995,
    Li-gw-investigation-interfaceinduced-2009}.

Thus, between macroscopic electrostatics, which requires an additional model
description of the interface, and detailed atomistic calculations, an
intermediate level of description is of interest: a simplified microscopic
electrostatic model in which a finite spatial scale of polarization is
specified explicitly, while the dielectric properties of the medium can be
characterized by a small number of effective parameters. Such a model should
reproduce the macroscopic dielectric permittivity and the classical asymptotic
form of the image potential far from the interface, while at the same time
describing the induced-charge distribution and the regular behavior of the
self-interaction potential at atomic distances.

To construct such a description, we consider a model of a polarizable crystal
lattice in which each atom is represented by two spatially extended charge
distributions of opposite signs. Under an electric field their relative
positions and shapes can change, which allows the shift and deformation
contributions to the polarization to be taken into account, respectively. For
Gaussian charge distributions, the model permits an analytical determination
of the nonlocal dielectric permittivity of a homogeneous medium and a
subsequent calculation of the induced-charge distribution and the
self-interaction potential in a system with an interface. The finite spatial
extent of the charge distributions sets the microscopic scale of the
dielectric response and ensures regular electrostatic interaction at short
distances.

An essential feature of the proposed approach is the possibility of separating
macroscopic and short-range interface characteristics. The macroscopic values
of the dielectric permittivity determine the long-range asymptotic behavior of
the self-interaction potential but do not fix its behavior at atomic
distances. Therefore, media with the same bulk dielectric permittivities may
have different short-range parts of the self-interaction potential. In an
effective theory, short-range interface properties can be incorporated into
generalized boundary conditions for the envelope function~\cite{
    Rodina-general-boundary-conditions-2002}.
In the present work, the obtained microscopic profile of the self-interaction
potential is used to determine the corresponding surface parameter $W$.

The aim of this work is to establish a relation between the microscopic model
of polarization and an effective description of a dielectric interface. In
Sec.~\ref{sec:theory_interaction}, the polarizable-lattice model is introduced.
In Sec.~\ref{sec:inf_medium}, the nonlocal dielectric permittivity of an
infinite medium is determined and expressions for the induced charge and the
polarization self-energy are obtained. In Sec.~\ref{sec:programm}, the
self-interaction potential is calculated for planar and spherical boundaries,
and the surface parameter $W$ is determined. The relation between the resulting
electrostatic description and the polarization contribution to the electron
self-energy is then discussed.

\section{Model}
\label{sec:theory_interaction}

To describe the dielectric response on short spatial scales, consider a
crystal lattice of localized polarizable elements located at positions
$\V r_i$. A representation of the dielectric response in terms of localized
atomic contributions also arises in more detailed microscopic approaches, in
which local polarizabilities are determined from electronic-structure
calculations~\cite{
    Giustino-theory-atomicscale-dielectric-2005,
    Wang-motifbased-polarization-model-2007,
    Ortuno-realspace-dielectric-response-1979}.
Here we use a simpler model approach: instead of calculating the local response
from first principles, the spatial rearrangement of charge in individual
polarizable elements is specified phenomenologically as a displacement
and deformation of the charge density $ρ(\V r)$ relative to the neutralizing
background $-ρ(\V r)$.

A microscopic example of such a localized charge distribution is the electron
density associated with a localized Wannier function $|\psi_{\V R}(\V r)|^2$,
which accounts for the effects of interatomic interactions and chemical-bond
formation in crystals~\cite{
    Giustino-theory-atomicscale-dielectric-2005,
    Resta-theory-polarization-modern-2007,
    Marzari-maximally-localized-wannier-2012}.
The choice of the neutralizing background as $-\rho(\V r)$ ensures the
compensation of the charge density in the unperturbed model and hence the
absence of the static potential $U_0(\V r)$ that these charge distributions
would otherwise produce. This makes it possible to consider the induced
polarization response separately from the static periodic potential of the
real crystal, which is not explicitly included in the present model.

In such a model, the change in the charge density of the
$i$th element can be represented as a sum
\begin{equation}
    δρ_i(\V r) = δρ_i^{\rm shift}(\V r) + δρ_i^{\rm def}(\V r),
\end{equation}
where
\begin{equation}
    δρ_i^{\rm shift}(\V r) = ρ(\V r - \V u_i - \V r_i) - ρ(\V r - \V r_i)
\end{equation}
describes a rigid shift of the charge density $ρ(\V r)$ by the vector $\V u_i$
relative to the point $\V r_i$, while $δρ_i^{\rm def}(\V r)$ is the remaining
component with zero total charge and zero dipole moment,
\begin{equation}
    \label{eq:dipole_zero_rho_def}
    \int δρ_i^{\rm def}(\V r)\dd\Vr = 0, \quad \int \Vr\,δρ_i^{\rm def}(\V r) \dd\Vr = 0.
\end{equation}
Thus, the dipole moment of the $i$th polarizable element is
$\V d_i = Q \V u_i$, where $Q = \int ρ(\V r) \dd\Vr$.

Within linear response, we assume the displacement $\V u_i$ to be small. In
the minimal model considered here, the deformation part of the linear response
$δρ_i^{\rm def}(\V r)$ is parametrized by the same vector $\V u_i$, without
introducing additional local degrees of freedom. The components of the change
in charge density then take the form
\begin{align}
    δρ_i^{\rm shift}(\V r) &= -u_{iα}\frac{∂ ρ}{∂ r_α}(\V r - \V r_i)\,,
    \\
    δρ_i^{\rm def}(\V r) &= u_{iα} f_α(\V r - \V r_i),
\end{align}
where the functions $f_α(\V r)$ specify the linear relation between the charge
density variation and the vector $u_{iα}$ and, by virtue of
(\ref{eq:dipole_zero_rho_def}), satisfy
\begin{equation}
    \label{eq:dipole_zero}
    \int f_α(\Vr)\dd\Vr = 0, \quad \int r_β f_α(\Vr)\dd\Vr = 0,
\end{equation}
for any $α, β = x, y, z$.

In the Fourier representation, the total change in charge density is
\begin{equation}
δρ_i(\V k) = \intδρ_i(\V r)e^{-i\Vk\Vr}\dd\Vr=u_{iα} \tilde{f}_α(\Vk) e^{-i\V k \V r_i},
\end{equation}
where
\begin{equation}
\tf_α(\Vk) = -i k_α ρ(\V k) + f_α(\V k).
\end{equation}

The electrostatic interaction energy of the charge-density changes of the
$i$th and $j$th atoms is
\begin{equation}
    W_{ij} = 4π\int\frac{δρ_i(\V k)δρ_j(-\V k)}{k^2}\frac{\dd\Vk}{(2π)^3} = M_{iα,jβ}u_{iα}u_{jβ},
\end{equation}
where
\begin{equation}
    \label{eq:interaction_matrix}
    M_{iα,jβ} = 4π\int \frac{\tf_α(\V k)\tf_β^*(\V k)}{k^2}e^{-i\V k(\Vr_i-\Vr_j)}\frac{\dd\Vk}{(2π)^3}.
\end{equation}
The matrix $M_{iα,jβ}$ characterizes the electrostatic interaction between the
polarizations of the $i$th and $j$th atoms and accounts for the distance
between them. The total electrostatic energy of the polarized lattice is
quadratic in the displacement vectors $\V u_i$,
\begin{equation}
    U = \frac{1}{2}\sum_{i,j} W_{ij} = \frac{1}{2}\sum_{i,j} M_{iα,jβ}u_{iα}u_{jβ}.
\end{equation}
Note that for $i=j$ the above expression correctly accounts for the
polarization energy of an individual atom, $\frac{1}{2} W_{ii}$, with the
proper factor $1/2$.

\section{Infinite medium}
\label{sec:inf_medium}

\subsection{Polarization and response to an external field\label{sec:theory_external_field_response}}

Consider the response of the polarizable lattice to an external electric
field. We assume that, on the spatial and temporal scales considered, one can
neglect retardation of the interaction between polarizable elements associated
with the finite speed of light, as well as the finite response time of the
electronic subsystem of individual atoms. Under these conditions, the response
can be described by the relations below without explicitly including frequency
dispersion.

To describe the spatial structure of the response, introduce the polarization
density $\V P_i(\Vr)$ of an individual polarizable element. The quantity
$\V P_i(\Vr)$ is \emph{microscopic}: it describes the spatial distribution of
polarization on the atomic scale and should not be identified with the
macroscopic polarization of continuum electrodynamics. The macroscopic
polarization will be introduced below when the long-wavelength response of the
medium is considered. The change in charge density is related to the
microscopic polarization by
\begin{equation}
    δρ_i(\Vr)
    =
    -\div \V P_i(\Vr).
    \label{eq:rho_from_polarization}
\end{equation}

In accordance with the decomposition of the charge-density variation
introduced in Sec.~\ref{sec:theory_interaction}, represent the polarization as
a sum of shift and deformation contributions,
\begin{equation}
    P_{iα}(\Vr)
    =
    P_{iα}^{\rm shift}(\Vr)
    +
    P_{iα}^{\rm def}(\Vr).
    \label{eq:polarization_decomposition}
\end{equation}

The shift part of the polarization corresponds to a rigid displacement of the
charge density $ρ(\Vr)$ by the vector $\V u_i$ and has the form
\begin{equation}
    P_{iα}^{\rm shift}(\Vr)
    =
    u_{iα}ρ(\Vr-\Vr_i).
    \label{eq:polarization_shift_r}
\end{equation}
Indeed, using $δρ_i^{\rm shift}=-\div\V P_i^{\rm shift}$,
Eq.~(\ref{eq:polarization_shift_r}) reproduces the shift part of the
charge-density variation introduced above. In the Fourier representation,
\begin{equation}
    P_{iα}^{\rm shift}(\Vk)
    =
    u_{iα}ρ(\Vk)e^{-i\Vk\Vr_i}.
    \label{eq:polarization_shift_k}
\end{equation}

Relation~(\ref{eq:rho_from_polarization}) uniquely determines only the
longitudinal component of the polarization. In the model considered here, the
deformation part is assumed to contain no transverse component. Therefore,
\begin{equation}
    P_{iα}^{\rm def}(\Vk)
    =
    \frac{i k_α}{k^2}
    δρ_i^{\rm def}(\Vk)
    =
    \frac{i k_α f_β(\Vk)}{k^2}
    u_{iβ}e^{-i\Vk\Vr_i}.
    \label{eq:polarization_def}
\end{equation}
This definition ensures that
$\div\V P_i^{\rm def}(\Vr) = -δρ_i^{\rm def}(\Vr)$. A separate treatment of
the transverse deformation polarization is unnecessary unless one considers
the electrodynamic response to electromagnetic radiation whose wavelength is
comparable to the characteristic scale of $ρ(\Vr)$.

The total microscopic polarization of the $i$th element in the Fourier
representation is
\begin{equation}
    P_{iα}(\Vk)
    =
    \mathscr{B}_{αβ}(\Vk)
    u_{iβ}e^{-i\Vk\Vr_i},
    \label{eq:polarization_atom}
\end{equation}
where
\begin{equation}
    \label{eq:B_tensor}
    \mathscr{B}_{αβ}(\Vk) = δ_{αβ}\,ρ(\Vk)
        +
        \frac{i k_α f_β(\Vk)}{k^2}.
\end{equation}
Owing to the conditions~(\ref{eq:dipole_zero}), the function
$f_α(\Vk)=\mathcal{O}(k^2)$ as $\Vk→0$, so the deformation contribution
vanishes in the long-wavelength limit. Taking $ρ(\Vk\,{=}\,0)=Q$, we obtain
$\lim_{\Vk→0}\V P_i(\Vk) =  Q\V u_i = \V d_i$.

The interaction energy of the $i$th polarizable element with the external
electric field is
\begin{equation}
    w_i
    =
    -\int
    P_{iα}(\Vr)
    E^{\rm ext}_α(\Vr)
    \dd\Vr .
    \label{eq:polarization_external_energy}
\end{equation}
Passing to the Fourier representation and substituting
Eq.~(\ref{eq:polarization_atom}), we obtain
\begin{equation}
\begin{split}
    w_i
    =
    -\int
    E^{\rm ext}_α(-\Vk)
    \mathscr{B}_{αβ}(\Vk)
    u_{iβ}e^{-i\Vk\Vr_i}
    \frac{\dd\Vk}{(2π)^3}.
\end{split}
\label{eq:polarization_energy}
\end{equation}

The force acting on the $i$th polarizable element and producing the
displacement $u_{iγ}$ is defined as
\begin{equation}
    F_{iγ}
    =
    -\frac{∂ w_i}{∂ u_{iγ}}.
    \label{eq:generalized_force_definition}
\end{equation}
After the substitution $\Vk\to-\Vk$, we obtain
\begin{equation}
\begin{split}
    F_{iγ}
    =
    \int
    E^{\rm ext}_α(\Vk)
    \left(
        δ_{αγ}ρ(-\Vk)
        -
        \frac{i k_α f_γ(-\Vk)}{k^2}
    \right)
    e^{i\Vk\Vr_i}
    \frac{\dd\Vk}{(2π)^3}.
\end{split}
\label{eq:generalized_force}
\end{equation}
For a uniform field, we recover the natural expression
$\V F_i = Q\V E^{\rm ext}$ for the force acting on a charge $Q$.

\subsection{Definition of the dielectric permittivity}
\label{sec:theory_dielectric_permittivity}

In the linear approximation, the energy of the polarizable lattice in an
external electric field is
\begin{equation}
    \label{eq:U}
    U
    =
    \frac{1}{2}
    \sum_{ij}
    M_{iα,jβ}
    u_{iα}u_{jβ}
    -
    \sum_i F_{iα}u_{iα}.
\end{equation}
The energy minimum is determined by the system of linear equations
\begin{equation}
    \label{eq:external_field_response}
    \sum_j
    M_{iα,jβ}u_{jβ}
    =
    F_{iα}.
\end{equation}
The Coulomb interaction between charge-density variations, including the field
created by the polarization of the lattice itself, is already included in the
matrix $M_{iα,jβ}$.

Using the Poisson summation formula
\begin{equation}
    \sum_i
    e^{-i(\Vk-\V q)\Vr_i}
    =
    \frac{(2π)^3}{V}
    \sum_{\V g}
    δ(\Vk-\V q-\V g),
    \label{eq:poisson_lattice}
\end{equation}
where $V$ is the unit-cell volume and $\V g$ are reciprocal-lattice vectors,
the Fourier transform of the force can be written as
\begin{equation}
    F_α(\Vk)
    =
    \frac{1}{V}
    \sum_{\V g}
    \mathscr{B}_{βα}^*(\Vk-\V g)
    E_β^{\rm ext}(\Vk-\V g).
    \label{eq:force_lattice}
\end{equation}
For the left-hand side of Eq.~(\ref{eq:external_field_response}), we
similarly obtain
\begin{equation}
\begin{split}
    &\sum_{ij}
    M_{iα,jβ}u_{jβ}
    e^{-i\Vk\Vr_i}
    \\
    &\qquad =
    \frac{4π}{V}
    \left[
        \frac{
            \tilde f_α^*(\Vk)
            \tilde f_β(\Vk)
        }{k^2}
        +
        \mathscr{A}_{αβ}(\Vk)
    \right]
    u_β(\Vk),
\end{split}
\label{eq:matrix_M_theor}
\end{equation}
where
\begin{equation}
    \label{eq:A_tensor}
    \mathscr{A}_{αβ}(\Vk)
    =
    \sum_{\V g\ne0}
    \frac{
        \tilde f_α^*(\Vk-\V g)
        \tilde f_β(\Vk-\V g)
    }{
        (\Vk-\V g)^2
    }.
\end{equation}

Thus, Eq.~(\ref{eq:matrix_M_theor}) explicitly separates the
long-wavelength contribution with $\V g=0$ from the sum over nonzero
reciprocal-lattice vectors. The matrix $\mathscr{A}_{αβ}(\Vk)$ is determined
by the Fourier components of the microscopic polarization response on spatial
scales of the order of the unit cell. It includes contributions from both the
original charge distribution $ρ(\Vr)$ and its deformation component
$f_α(\Vr)$, as well as the mixed contribution between them.

It also follows from definition~(\ref{eq:A_tensor}) that
$\mathscr{A}_{αβ}$ is a Hermitian non-negative-definite matrix. In what
follows, it is assumed to be nonsingular for the polarization modes under
consideration.

Substituting Eqs.~(\ref{eq:force_lattice}) and
(\ref{eq:matrix_M_theor}) into Eq.~(\ref{eq:external_field_response}), we
obtain
\begin{multline}
    4π
    \left[
        \frac{
            \tilde f_α^*(\Vk)
            \tilde f_β(\Vk)
        }{k^2}
        +
        \mathscr{A}_{αβ}(\Vk)
    \right]
    u_β(\Vk)
    \\
    =
    \sum_{\V g}
    \mathscr{B}_{γα}^*(\Vk-\V g)
    E_γ^{\rm ext}(\Vk-\V g).
\label{eq:displacement_equation}
\end{multline}
We now consider an external field that varies smoothly on the scale of the
unit cell. For $\Vk$ in the first Brillouin zone, its Fourier components that
differ by a nonzero reciprocal-lattice vector can be neglected:
\begin{equation}
    E_α^{\rm ext}(\Vk-\V g)
    \simeq0,
    \qquad
    \V g\ne0.
\end{equation}
Then Eq.~(\ref{eq:displacement_equation}) takes the form
\begin{equation}
    4π
    \left[
        \frac{
            \tilde f_α^*(\Vk)
            \tilde f_β(\Vk)
        }{k^2}
        +
        \mathscr{A}_{αβ}(\Vk)
    \right]
    u_β(\Vk)
    =
    \mathscr{B}_{γα}^*(\Vk)
    E_γ^{\rm ext}(\Vk).
    \label{eq:displacement_external}
\end{equation}

We now introduce the macroscopic polarization as the long-wavelength
component of the total microscopic polarization. Taking
Eq.~(\ref{eq:B_tensor}) into account, it is
\begin{equation}
    \label{eq:polarization}
    P_α(\Vk)
    =
    \mathscr{B}_{αβ}(\Vk)u_β(\Vk).
\end{equation}
Thus, $\V P(\Vk)$ is no longer the polarization of an individual atom
introduced in Sec.~\ref{sec:theory_external_field_response}, but represents
the response of the medium averaged over the unit cell.

The total macroscopic electric field is the sum of the external field and the
field created by this polarization,
\begin{equation}
    E_α(\Vk)
    =
    E_α^{\rm ext}(\Vk)
    +
    E_α^{\rm pol}(\Vk).
    \label{eq:total_field}
\end{equation}
When retardation is neglected, the field produced by the polarization is
determined by its longitudinal component:
\begin{equation}
    E_α^{\rm pol}(\Vk)
    =
    -4π
    \frac{k_α k_β}{k^2}
    P_β(\Vk).
    \label{eq:polarization_field}
\end{equation}
Consequently,
\begin{equation}
    E_α^{\rm ext}(\Vk)
    =
    E_α(\Vk)
    +
    4π
    \frac{k_α k_β}{k^2}
    P_β(\Vk).
    \label{eq:external_total_field}
\end{equation}
The transverse component of the polarization field is not included in the
adopted approximation, so the transverse component of the total field
coincides with the corresponding component of the external field.

Substituting Eqs.~(\ref{eq:external_total_field}) and
(\ref{eq:polarization}) into Eq.~(\ref{eq:displacement_external}), we obtain
\begin{multline}
    4π
    \left[
        \frac{
            \tilde f_α^*(\Vk)
            \tilde f_β(\Vk)
        }{k^2}
        +
        \mathscr{A}_{αβ}(\Vk)
    \right]
    u_β(\Vk)
    =
    \mathscr{B}_{γα}^*(\Vk)E_γ(\Vk)
    \\
    +
    4π
    \mathscr{B}_{γα}^*(\Vk)
    \frac{k_γ k_δ}{k^2}
    \mathscr{B}_{δβ}(\Vk)
    u_β(\Vk).
    \label{eq:before_cancellation}
\end{multline}
The long-wavelength Coulomb contribution on the left-hand side of
Eq.~(\ref{eq:before_cancellation}) exactly cancels the field created by the
macroscopic polarization. As a result,
\begin{equation}
    4π
    \mathscr{A}_{αβ}(\Vk)
    u_β(\Vk)
    =
    \mathscr{B}_{γα}^*(\Vk)
    E_γ(\Vk)
    .
    \label{eq:displacement_compact}
\end{equation}

Thus, after the self-consistent macroscopic field has been separated out, the
response is determined by the matrix $\mathscr{A}_{αβ}(\Vk)$, which contains
the short-range components of the microscopic polarization. From
Eq.~(\ref{eq:displacement_compact}) we obtain
\begin{equation}
    \label{eq:displacement}
    u_α(\Vk)
    =
    \frac{
        \mathscr{A}^{-1}_{αβ}(\Vk)
    }{4π}
    \mathscr{B}_{γβ}^*(\Vk)
    E_γ(\Vk).
\end{equation}

Substituting this expression into Eq.~(\ref{eq:polarization}), we find the
relation between the macroscopic polarization and the total macroscopic field,
\begin{equation}
    P_α(\Vk)
    =
    \chi_{α\mu}(\Vk)E_\mu(\Vk),
\end{equation}
where the susceptibility takes the compact form
\begin{equation}
    \chi_{α\mu}(\Vk)
    =
    \frac{1}{4π}
    \mathscr{B}_{αγ}(\Vk)
    \mathscr{A}^{-1}_{γβ}(\Vk)
    \mathscr{B}_{\muβ}^*(\Vk)
    .
    \label{eq:chi_compact}
\end{equation}

Consider now the long-wavelength limit. It follows from the conditions
(\ref{eq:dipole_zero}) that the expansion of $f_α(\Vk)$ contains no zeroth-
or first-order terms in $\Vk$:
\begin{equation}
    f_α(\Vk)
    =
    S_{αβγ}
    k_β k_γ
    +
    \mathcal{O}(k^3),
    \label{eq:f_asymptoptic}
\end{equation}
where
\begin{equation}
    S_{αβγ}
    =
    -\frac{1}{2}
    \int
    f_α(\Vr)r_β r_γ
    \dd\Vr.
\end{equation}
Consequently,
\begin{equation}
    \mathscr{B}_{αβ}(\Vk)
    =
    δ_{αβ}ρ(\Vk)
    +
    \mathcal{O}(k).
\end{equation}
Therefore, in the long-wavelength approximation,
\begin{equation}
    \chi_{αβ}(\Vk)
    =
    \frac{
        |ρ(\Vk)|^2
    }{4π}
    \mathscr{A}^{-1}_{αβ}(\Vk)
    +
    \mathcal{O}(k).
    \label{eq:chi_longwave}
\end{equation}

The dielectric permittivity relating the macroscopic polarization and electric
field is defined as
\begin{equation}
    \varepsilon_{αβ}(\Vk)
    =
    δ_{αβ}
    +
    4π\chi_{αβ}(\Vk),
\end{equation}
and therefore, in the long-wavelength approximation,
\begin{equation}
    \varepsilon_{αβ}(\Vk)
    =
    δ_{αβ}
    +
    |ρ(\Vk)|^2
    \mathscr{A}^{-1}_{αβ}(\Vk)
    +
    \mathcal{O}(k)
    .
    \label{eq:epsilon}
\end{equation}

\subsection{Gaussian charges}
\label{sec:theory_gauss_rho}

\begin{figure*}[t!]
    \centering
    \includegraphics[scale=0.85]{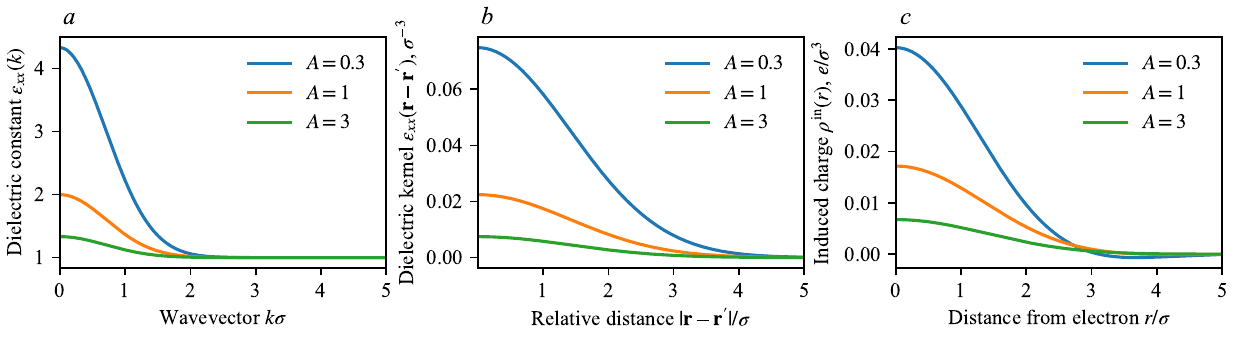}
    \caption{(a) Dependence of the diagonal component $\varepsilon_{xx}(\Vk)$ on the wave-vector magnitude according to Eq.~(\ref{eq:epsilon_gauss}). (b) Radial dependence of the diagonal component of the dielectric-permittivity kernel $\varepsilon_{xx}(\Vr - \Vr')$ in the coordinate representation according to Eq.~(\ref{eq:epsilon_gauss_r}). The delta-function contribution to $\varepsilon_{xx}(\Vr - \Vr')$ is not shown. (c) Dependence of the induced-charge density on the distance from the electron according to Eq.~(\ref{eq:rho_induced_r}). The curves are shown for different values of the parameter $A$.}
    \label{fig:Gauss}
\end{figure*}

To obtain explicit expressions, represent the local charge distribution as a
sum of smooth and short-range components,
\begin{equation}
    ρ(\Vr)
    =
    ρ_σ(\Vr)+ρ_{\rm mod}(\Vr).
\end{equation}
This decomposition can be regarded as an approximate description of a
localized electron density, such as the density of a Wannier function.
In addition to a smooth localized component, such a density may exhibit
short-range features associated with the positions of atomic nuclei and
chemical bonds~\cite{
    Zicovich-Wilson-characterization-electronic-structure-2002}.
We choose the smooth component in Gaussian form,
\begin{equation}
    \label{eq:rho}
    ρ_σ(\Vr)
    =
    \frac{Q}{(2\piσ^2)^{3/2}}
    \exp\left(-\frac{r^2}{2σ^2}\right).
\end{equation}
Here $Q$ is the total charge of the distribution, and $σ$ characterizes its
spatial extent. The residual component $ρ_{\rm mod}(\Vr)$ describes a
short-range modulation of the charge density on the scale of the lattice
constant $a$. We choose it so that it does not change the total charge or the
dipole moment of the polarizable element,
\begin{equation}
    \intρ_{\rm mod}(\Vr)\dd\Vr=0,
    \qquad
    \int\Vrρ_{\rm mod}(\Vr)\dd\Vr=0.
\end{equation}
Therefore, $ρ_{\rm mod}(\Vk)=\mathcal{O}(k^2)$ as $k\to0$, although its
short-wavelength Fourier components can make a substantial contribution to
the matrix $\mathscr A_{αβ}(\Vk)$.

The short-range modulation $ρ_{\rm mod}(\Vr)$, as well as the deformation
part of the response $f_α(\Vr)$, will be included effectively through the
matrix $\mathscr A_{αβ}(\Vk)$ defined by Eq.~(\ref{eq:A_tensor}). The
contribution of the smooth Gaussian component to this matrix is exponentially
small in the regime considered and will be neglected below.

The strict continuum limit corresponds to $σ\gg a$. The Gaussian form factor
\begin{equation}
    ρ_σ(\Vk)
    =
    Q\exp\!\left(-\frac{k^2σ^2}{2}\right)
    \label{eq:rho_gauss_k}
\end{equation}
restricts the wave vectors relevant to the nonlocal response to the region
$kσ\lesssim1$. Therefore, for $σ\gg a$ they automatically satisfy
\begin{equation}
    ka\lesssim\frac{a}{σ}\ll1,
\end{equation}
which is consistent with the long-wavelength approximation used to derive
Eq.~(\ref{eq:epsilon}).

In practice, the contribution of lattice discreteness from the smooth Gaussian
component becomes small already for $σ\sim a$. For example, for a simple cubic
lattice the nearest nonzero reciprocal-lattice vectors have magnitude
$g=2\pi/a$. For a purely Gaussian component, the corresponding contribution
contains the factor
\begin{equation}
    \label{eq:longwave}
    \exp(-σ^2g^2)
    =
    \exp\!\left(-4\pi^2\frac{σ^2}{a^2}\right).
\end{equation}
It is equal to $7.2\times10^{-18}$ for $σ=a$ and
$5.2\times10^{-5}$ for $σ=a/2$. With a further decrease in $σ/a$, individual
reciprocal-lattice vectors become important, and the result begins to depend
on the specific lattice structure. Such a refinement lies beyond the scope of
the present simple model.

In the long-wavelength approximation, the dependence of
$\mathscr{A}_{αβ}(\Vk)$ on $\Vk$ can be neglected. For a medium with cubic
symmetry,
\begin{equation}
    \mathscr{A}_{αβ}(\Vk)
    \simeq
    \mathscr{A}δ_{αβ},
\end{equation}
which allows us to introduce the dimensionless scalar parameter
\begin{equation}
    A=\frac{\mathscr{A}}{Q^2}.
    \label{eq:A_dimensionless}
\end{equation}
According to Eq.~(\ref{eq:epsilon}), this parameter is directly related to the
long-wavelength dielectric permittivity:
\begin{equation}
    \varepsilon ≡ \varepsilon(\Vk\,{=}\,0)
    =
    1+\frac{1}{A},
    \qquad
    A=\frac{1}{\varepsilon - 1}.
    \label{eq:A_epsilon}
\end{equation}
Thus, the parameter $A$ characterizes the effective stiffness of the
polarization response arising from the short-range structure of the induced
charge density. Even for uniform macroscopic polarization, relative
displacements and deformations of localized charge distributions produce an
inhomogeneous electric field and an associated energy. It is this energy that
determines the restoring force opposing polarization of the medium and, hence,
its long-wavelength dielectric permittivity.
At the same time, $σ$ sets the spatial nonlocality scale of the dielectric
permittivity. The explicit form of the interaction matrix
(\ref{eq:interaction_matrix}) for Gaussian charges will be given in the next
section.

In the long-wavelength approximation, Eqs.~(\ref{eq:epsilon}) and
(\ref{eq:rho_gauss_k}) give
\begin{equation}
    \varepsilon_{αβ}(\Vk)
    =
    δ_{αβ}
    \left(
        1+\frac{e^{-k^2σ^2}}{A}
    \right)
    .
    \label{eq:epsilon_gauss}
\end{equation}
In the coordinate representation, the corresponding dielectric-permittivity
kernel is
\begin{equation}
    \varepsilon_{αβ}(\Vr - \Vr')
    =
    δ_{αβ}
    \left[
        δ(\Vr - \Vr')
        +
        \frac{
            e^{-(\Vr - \Vr')^2/(4σ^2)}
        }{
            (4πσ^2)^{3/2}A
        }
    \right].
    \label{eq:epsilon_gauss_r}
\end{equation}

The dependence of the diagonal component
$\varepsilon_{xx}(\Vk) = \varepsilon_{yy}(\Vk) = \varepsilon_{zz}(\Vk)$ on
the wave vector is shown in Fig.~\ref{fig:Gauss}(a). As $k\to0$, it tends to
the macroscopic value $1+1/A$, whereas for $kσ\gtrsim1$ the polarization
contribution is exponentially suppressed. Thus, substantial spatial
dispersion is concentrated in the region $kσ\lesssim1$.

In the coordinate representation, the nonlocal part of the kernel has a
Gaussian profile with the characteristic scale $σ$, as shown in
Fig.~\ref{fig:Gauss}(b). The delta-function contribution in
Eq.~(\ref{eq:epsilon_gauss_r}), corresponding to the vacuum part of the
dielectric permittivity, is not shown in the figure.

A finite value of $σ$ leads to spatial nonlocality of the dielectric response
on a scale of the order of $σ$. The relation between the macroscopic electric
displacement and electric field takes the form
\begin{align}
    \label{eq:D_k}
    D_α(\Vk)
    &=
    \varepsilon_{αβ}(\Vk)E_β(\Vk),
    \\
    D_α(\Vr)
    &=
    \int
    \varepsilon_{αβ}(\Vr-\Vr')
    E_β(\Vr')
    \dd\Vr'.
\end{align}

Using the obtained dielectric permittivity, consider the response of an
infinite medium to an introduced point charge. For an electron,
\begin{equation}
    ρ^{\rm ext}(\Vr)=-eδ(\Vr).
\end{equation}
Gauss's equations for the electric displacement and the total electric field
give
\begin{align}
    ik_α D_α(\Vk)
    &=
    4\piρ^{\rm ext}(\Vk),\\
    ik_α E_α(\Vk)
    &=
    4\pi\bigl[
        ρ^{\rm ext}(\Vk)+ρ^{\rm in}(\Vk)
    \bigr].
\end{align}
Using Eqs.~(\ref{eq:epsilon_gauss}) and (\ref{eq:D_k}), we obtain the induced
charge density,
\begin{align}
    ρ^{\rm in}(\Vk)
    &=
    \frac{e}{
        1+A e^{σ^2k^2}
    },
    \label{eq:rho_induced_k}
    \\
    ρ^{\rm in}(\Vr)
    &=
    e
    \int
    \frac{
        e^{i\Vk\Vr}
    }{
        1+A e^{σ^2k^2}
    }
    \frac{\dd\Vk}{(2π)^3}.
    \label{eq:rho_induced_r}
\end{align}
It has the radial dependence shown in Fig.~\ref{fig:Gauss}(c).

Knowing the induced charge density, one can determine the electrostatic
potential created by it at a distance $r$ from the introduced electron,
\begin{equation}
    \phi^{\rm in}(r)
    =
    \frac{2e}{π r}
    \int_0^\infty
    \frac{
        \sin(kr)
    }{
        k\left(
            1+A e^{σ^2k^2}
        \right)
    }
    \dd k.
    \label{eq:phi_induced_r}
\end{equation}

The polarization contribution to the energy of a point electron in an
infinite medium is
\begin{equation}
    V_{\rm el}
    =
    -\frac{e}{2}\phi^{\rm in}(0)
    =
    \frac{e^2}{2\sqrt{π}σ}
    \operatorname{Li}_{1/2}
    \!\left(-\frac{1}{A}\right).
    \label{eq:V_el}
\end{equation}
The factor $1/2$ accounts for the gradual formation of the induced charge when
the external charge is introduced into the polarizable medium. The function
$\operatorname{Li}_{1/2}(x)$ is the polylogarithm of order $1/2$, which arises
from the structure of the integral (\ref{eq:phi_induced_r}) at $r=0$.

\section{Numerical calculation}
\label{sec:programm}

The analytical expressions obtained in the previous section refer to a
homogeneous infinite medium. To calculate the self-interaction potential in a
system with an interface, we return to the discrete polarizable-lattice model
and write explicitly the interaction matrix and the force that polarizes each
atom due to the introduced electron.

The interaction energy of two identical Gaussian charge distributions with
characteristic width $σ$, whose centers are separated by a distance $r$, is
given by~\cite{Elking-gaussian-induced-dipole-2007}
\begin{equation}
    U_{σ}(r)
    =
    \frac{Q^2}{r}
    \erf\!\left(\frac{r}{2σ}\right).
    \label{eq:gaussian_interaction}
\end{equation}
The corresponding matrix of second derivatives (Hessian) is
\begin{multline}
    H_{αβ}(\Vr,σ)
    =
    \frac{∂^2 U_{σ}(r)}{∂ r_α∂ r_β}
    \\
    =
    Q^2\frac{
        δ_{αβ}
        -3r_α r_β/r^2
        -r_α r_β/(2σ^2)
    }{
        \sqrt{π}r^2σ
    }
    \exp\!\left(-\frac{r^2}{4σ^2}\right)
    \\
    -
    Q^2\frac{
        δ_{αβ}
        -3r_α r_β/r^2
    }{r^3}
    \erf\!\left(\frac{r}{2σ}\right).
    \label{eq:H_gauss}
\end{multline}
At $\Vr=0$, the corresponding limit is finite and is given by
\begin{equation}
    H_{αβ}(\Vr\,{=}\,0,σ)
    =
    -\frac{Q^2 δ_{αβ}}
    {6\sqrt{π}σ^3}.
    \label{eq:H_gauss_zero}
\end{equation}
Since the polarization of an atom corresponds to the relative displacement of
two charge distributions of opposite signs, their Coulomb-interaction
contribution to the interaction matrix $M_{iα,jβ}$ is
$-H_{αβ}(\Vr_i-\Vr_j,σ)$. In addition to the electrostatic interaction of the
explicitly specified smooth Gaussian distributions, the short-range structure
of the polarization response, which is not specified explicitly in the model,
must also be taken into account. We include this contribution
phenomenologically as an addition to the diagonal elements of the interaction
matrix $M_{iα,iα}$. The interaction matrix (\ref{eq:interaction_matrix}) then
takes the form
\begin{equation}
    \label{eq:matrix_M_gauss}
    M_{iα,jβ}
    =
    -H_{αβ}(\Vr_i-\Vr_j,σ)
    +
    M_{\rm loc}
    δ_{ij}δ_{αβ}.
\end{equation}
Neglecting the exponentially small contribution of the smooth Gaussian
component to the matrix $\mathscr{A}_{αβ}(\Vk)$, we obtain the relation of the
short-range component to the previously introduced dimensionless parameter
$A = \mathscr{A}/Q^2$:
\begin{equation}
    M_{\rm loc} = \frac{4\pi A Q^2}{a^3}.
\end{equation}
Thus, the spatial structure of the short-range modulation is not specified
explicitly, while its effect on the lattice polarizability is included through
the effective parameter $A$. Note that for fixed $A$ and $\sigma$, the
quantity $Q$ is not an independent parameter of the calculated
self-interaction potential because the dependence on $Q$ cancels after
minimization of the polarization energy.

We calculate the electron--atom interaction using the smooth Gaussian
component of the atomic charge density. The force acting on the displaceable
charge component of the $i$th atom due to an electron located at $\Vr_e$ is
\begin{gather}
    \label{eq:forces}
    F_{iα}=F_α(\Vr_i-\Vr_e),\\
    F_α(\Vr)
    =
    eQ\frac{r_α}{r^3}\!
    \left[
        \sqrt{\frac{2}{π}}\frac{r}{σ}
        \exp\!\left(-\frac{r^2}{2σ^2}\right)
        -
        \erf\!\left(\frac{r}{\sqrt{2}σ}\right)
    \right]\!.
\end{gather}

For a given position $\Vr_e$ of the electron, the numerical calculation is
performed as follows:
\begin{enumerate}
    \item the atomic positions $\{\Vr_i\}_{i=1}^N$ are specified;

    \item the matrix $M_{iα,jβ}$ and the forces $F_{iα}$ are constructed using Eqs.~(\ref{eq:matrix_M_gauss}) and (\ref{eq:forces});

    \item the system $\sum_j M_{iα,jβ}u_{jβ}=F_{iα}$ is solved to determine the displacements $\{\V u_i\}_{i=1}^N$.
\end{enumerate}

The obtained displacement values $u_{iα}$ minimize the total polarization
energy of the system defined by Eq.~(\ref{eq:U}). Considering this energy as a
function of the position $\Vr_e$ of the introduced electron, we define its
self-interaction potential as
\begin{equation}
    U_{\rm self}(\Vr_e)
    =
    \frac12
    \sum_{ij}
    M_{iα,jβ}u_{iα}u_{jβ}
    -
    \sum_i F_{iα}u_{iα}.
    \label{eq:self_energy}
\end{equation}

The induced charge density at the point $\Vr$, determined by the displacements
of the Gaussian charges, is
\begin{align}
    ρ^{\rm in}(\Vr, \Vr_e) &= \sum_{i=1}^N\frac{∂ρ_σ(\Vr-\Vr_i)}{∂ r_{iα}}u_{iα} 
    \\
    &=Q\sum_{i=1}^N\frac{(r_α-r_{iα})u_{iα}}{(2π)^{3/2}σ^5}
    \exp\!\left(-\frac{|\V r-\V r_i|^2}{2σ^2}\right).
    \label{eq:rho_induced_num}
\end{align}
The microscopic modulation of the charge density does not enter explicitly
into Eq.~(\ref{eq:rho_induced_num}). Its effect on the polarization response
is included through the parameter $A$, whereas
Eq.~(\ref{eq:rho_induced_num}) describes the smooth component of the induced
density.

\begin{figure}[t!]
    \centering
    \includegraphics[scale=0.85]{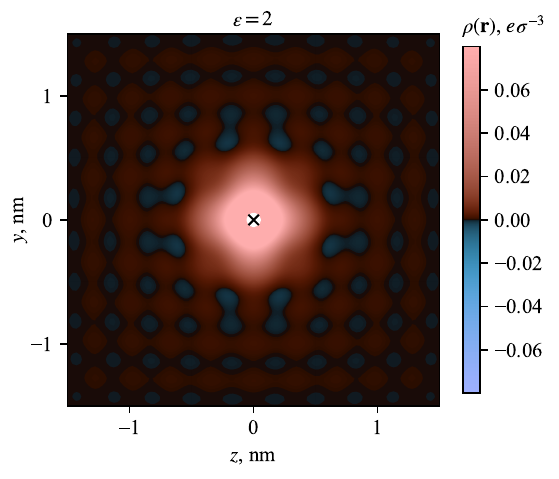}
    \caption{Distribution of the induced-charge density around an electron introduced into a dielectric medium with parameters $σ = 0.5a = 0.15$ nm and dielectric permittivity $ε=2$, specified by the parameter $A=1$. The plane $x = 0$ is shown. The cross marks the electron position $x = y = z = 0$.}
    \label{fig:rho_in}
\end{figure}

An example of the induced-charge distribution obtained in this way for a
simple cubic lattice of atoms is shown in Fig.~\ref{fig:rho_in}. A cloud of
positive charge forms around the introduced electron, in agreement with
Fig.~\ref{fig:Gauss}(c). At large distances from the electron, a weak
modulation of the induced density on the lattice scale is visible, associated
with lattice discreteness and the finite ratio $σ/a$.

\subsection{Planar interface}
\label{sec:flat}

\begin{figure}[t!]
    \centering
    \includegraphics[scale=0.85]{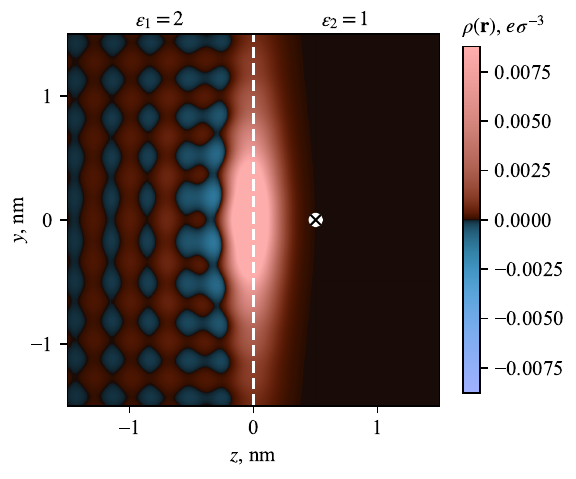}
    \caption{Distribution of the charge density induced by an electron near the surface of a dielectric medium with parameters $σ = 0.5a = 0.15$ nm and dielectric permittivity $ε=2$, specified by the parameter $A=1$. The plane $x=0$ is shown. The dashed line indicates the interface $z=0$, and the cross marks the point-electron position $x = y = 0$, $z = 0.5$ nm.}
    \label{fig:rho_flat}
\end{figure}

First consider the macroscopic description of a planar interface between a
dielectric with permittivity $ε_1$ and vacuum with permittivity $ε_2=1$. The
method of images determines the part of the electron self-interaction
potential that depends on the distance from the interface. In addition, an
electron deep inside the polarizable medium has the bulk polarization energy
$V_{\rm el}$ discussed in Sec.~\ref{sec:theory_gauss_rho}. Choosing the zero of
energy for an electron in vacuum, we obtain
\begin{equation}
    U_{\rm flat}(z)
    =
    \begin{cases}
        q_1/z+V_{\rm el}, & z<0,\\
        q_2/z,            & z>0,
    \end{cases}
    \label{eq:flat_macro}
\end{equation}
where $z$ is the electron coordinate along the normal to the interface. The
interface is located at $z=0$, with medium 1 occupying the half-space $z<0$
and medium 2 the half-space $z>0$. The coefficients $q_1$ and $q_2$ depend on
the dielectric contrast as
\begin{align}
    \label{eq:charges1}
    q_1 &= -\frac{e^2}{4ε_1}\frac{ε_1-ε_2}{ε_1+ε_2}\,,
    \\
    q_2 &= -\frac{e^2}{4ε_2}\frac{ε_1-ε_2}{ε_1+ε_2}\,.
    \label{eq:charges2}
\end{align}
The potential $U_{\rm flat}(z)$ diverges at $z = 0$, and this divergence is
regularized in the microscopic model.

Using the model constructed above, we investigate a system with a
dielectric--vacuum interface. We consider a simple cubic lattice with lattice
constant $a$ occupying the half-space $z < 0$. The surface is atomically flat,
and the centers of the atoms in the outermost surface layer have coordinate
$z = -a/2$, so that the plane $z=0$ lies midway between the last atomic
plane and the next, absent one.

Since only a finite number of atoms $N$ can be included in the numerical
calculation, only atoms of the semi-infinite cubic lattice located no farther
than $R_{\rm max}$ from the origin were retained. We used
$R_{\rm max} = 20 a$, which gives $N = 16776$ atoms. For this system size,
finite-size effects were negligible.

\begin{figure}[t!]
    \centering
    \includegraphics[scale=0.85]{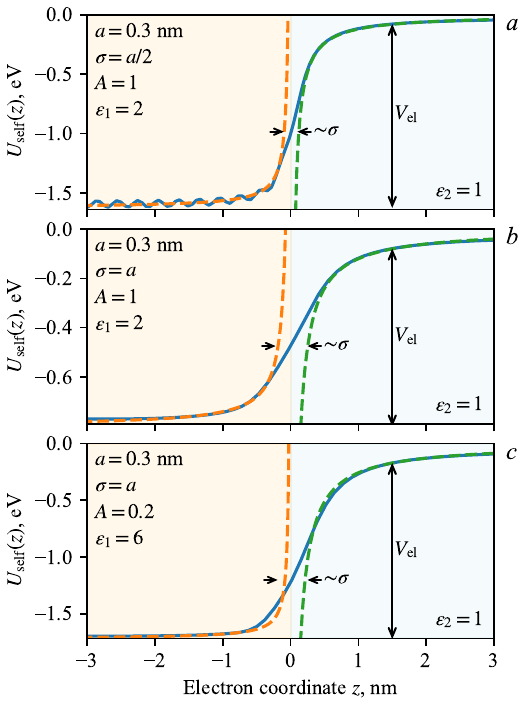}
    \caption{Electron self-interaction potential as a function of the coordinate $z$ across a planar interface between a polarizable medium and vacuum ($ε_2=1$). The polarizable medium is represented by a simple cubic lattice with lattice constant $a=0.3$ nm. Calculation parameters: $σ=0.15$ nm, $A=1$, $ε_1=2$ (a); $σ=0.3$ nm, $A=1$, $ε_1=2$ (b); $σ=0.3$ nm, $A=0.2$, $ε_1=6$ (c). Dashed lines show the macroscopic dependence (\ref{eq:flat_macro}).}
    \label{fig:flat-self-interaction}
\end{figure}

An example of the induced-charge distribution is shown in
Fig.~\ref{fig:rho_flat}, and the calculated self-interaction-potential profiles
$U_{\rm self}(z)$ are shown in Fig.~\ref{fig:flat-self-interaction}. Since the
self-interaction potential generally also depends on the fixed $x$ and $y$
coordinates of the electron, it was averaged over these coordinates within
one unit cell. Far from the interface, the numerical curves approach the
macroscopic asymptotics (\ref{eq:flat_macro}), with the bulk value
$V_{\rm el}$ inside the dielectric and zero in vacuum. At distances of the
order of $σ$ from the interface, the macroscopic $1/z$ dependence ceases to be
applicable, whereas the calculated self-interaction potential remains finite
and, for the parameters considered, varies monotonically across the interface.

The monotonicity of $U_{\rm self}(z)$ has a simple variational meaning. In the
continuum limit, as the electron is removed from the dielectric, the region of
space available for polarization of the medium relative to the electron
decreases monotonically. Since $U_{\rm self}$ is the minimum of the
polarization energy over all allowed polarization configurations, reducing
this region cannot lower its minimum. Consequently, $U_{\rm self}(z)$
increases as the electron moves from the dielectric into vacuum, and the
corresponding polarization force is directed toward the dielectric. The small
oscillations observed for $σ/a=1/2$ are associated with lattice discreteness
and disappear in the continuum limit.

It should be emphasized that the calculated $U_{\rm self}(z)$ describes only
the polarization contribution to the electron single-particle energy. In a
real semiconductor--dielectric structure, the change in the band edges at the
interface (band offset) must be added to it. In addition, if there is a spatial
distribution of free or fixed charges in the semiconductor, smooth band
bending can occur, and this is also not included in the present model. For a
semiconductor--vacuum interface, the corresponding energy offset on the vacuum
side is determined by the position of the vacuum level.

\subsection{Spherical geometry}
\label{sec:sphere}

Consider a sphere with dielectric permittivity $ε_1$ and radius $R$ surrounded
by vacuum ($ε_2 = 1$). For this system, the electron self-interaction potential
in the macroscopic approximation has the form~\cite{
    Efremov-makroskopicheskie-lokalnye-zaryadovye-1985ru}
\begin{equation}
    \label{eq:exact_sphere_potential}
    U_{\rm sphere}(r) = 
    \begin{cases}
        U_{\rm in}(r), & r<R\,, \\
        U_{\rm out}(r), & r>R\,, \\
    \end{cases}
\end{equation}
where $r$ is the distance from the center of the sphere and $U_{\rm in}(r)$ and
$U_{\rm out}(r)$ are defined as follows:
\begin{align}
    &U_{\rm in}(r) =
    \nonumber\\
    &-\frac{2q_1}{R}\biggl[\frac{R^2}{R^2-r^2}+\frac{1-α}{α}F\!\left(1;α;α+1;\frac{r^2}{R^2}\right)\biggr] + V_{\rm el},
    \label{eq:sphere_inside}
    \\
    &U_{\rm out}(r) = \frac{2q_2}{R}\left[\frac{R^2}{r^2-R^2}-\frac{R^2}{r^2}F\!\left(1;α;α+1;\frac{R^2}{r^2}\right)\right],
\end{align}
where $F(1;α;α+1;x)$ is the hypergeometric function and the parameter
$α = ε_2/(ε_1+ε_2)$ has been introduced. As for the planar interface, the
term $V_{\rm el}$ describes the bulk polarization energy in the dielectric,
and the energy of an electron far from the dielectric sphere is chosen as the
zero of energy.

The macroscopic expression (\ref{eq:exact_sphere_potential}) has a
singularity of the form $1/(r - R)$ near the spherical interface $r = R$. To
study the self-interaction potential on short length scales, we again apply
the discrete model developed above.

For the numerical calculation, consider a spherical fragment of a simple
cubic lattice of radius $R$, with its center located at the center of a unit
cell, between the nearest lattice sites. The fragment contains all atoms
satisfying $|\Vr_i|<R$. Here the radius $R$ determines both the radius of the
lattice fragment and the position of the macroscopic spherical interface. For
the value $R=14a$ used in the calculations, the system contains $N=11536$
atoms.

\begin{figure}[t!]
    \centering
    \includegraphics[scale=0.85]{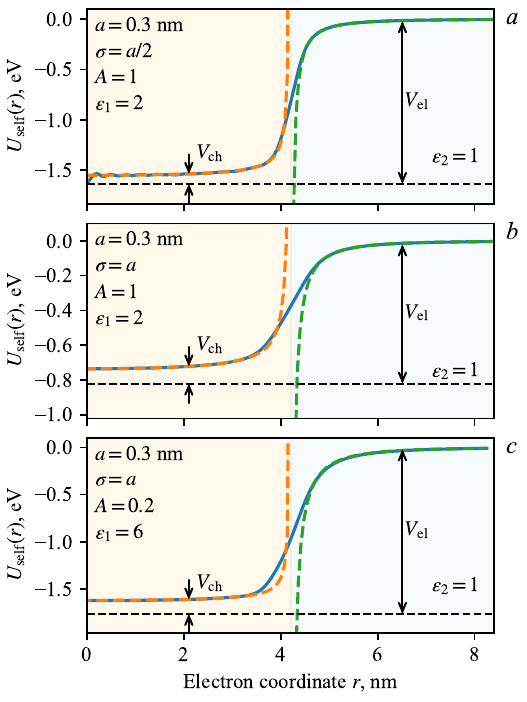}
    \caption{Electron self-interaction potential as a function of the distance $r$ from the center of a spherical fragment of a simple cubic lattice of radius $R=14a$ with lattice constant $a=0.3$ nm and dielectric permittivity $ε_1$, surrounded by vacuum ($ε_2=1$). Calculation parameters: $σ=0.15$ nm, $A=1$, $ε_1=2$ (a); $σ=0.3$ nm, $A=1$, $ε_1=2$ (b); $σ=0.3$ nm, $A=0.2$, $ε_1=6$ (c). Dashed lines show the macroscopic dependence (\ref{eq:exact_sphere_potential}). Arrows indicate the energies $V_{\rm el}$ and $V_{\rm ch}$.}
    \label{fig:sphere-self-interaction}
\end{figure}

By placing a test electron at different distances from the center of the
sphere, one can determine the dependence of its self-interaction potential on
$r$. The calculated curves $U_{\rm self}(r)$ are shown in
Fig.~\ref{fig:sphere-self-interaction}. Far from the spherical interface, the
numerical results agree with the macroscopic expression
(\ref{eq:exact_sphere_potential}), whereas in the region $|r-R|\sim σ$ the
macroscopic singularity $1/(r-R)$ is regularized and the self-interaction
potential remains finite. As for the planar interface, the transition across
the interface is monotonic for the parameters considered.

At the center of the sphere, its finite size produces an additional
contribution to the self-interaction potential. Substituting $r=0$ into
Eq.~(\ref{eq:sphere_inside}), we obtain
\begin{equation}
    V_{\rm ch}
    \equiv
    U_{\rm in}(0)-V_{\rm el}
    =
    \frac{e^2(ε_1-ε_2)}
         {2ε_1ε_2R}.
    \label{eq:charging_energy}
\end{equation}
For $ε_1\gg ε_2$, this expression reduces to the classical electrostatic
energy (including the factor 1/2) of a charged sphere of radius $R$ embedded
in a medium with permittivity $ε_2$,
\begin{equation}
    V_{\rm ch}
    \simeq
    \frac{e^2}{2ε_2R}.
\end{equation}
Thus, at the center of a sufficiently large sphere ($R \gg σ,a$), the
self-interaction potential is $U_{\rm self}(0) = V_{\rm el}+V_{\rm ch}$. The
shift by $V_{\rm ch}$ is shown in Fig.~\ref{fig:sphere-self-interaction}.

\subsection{Surface parameter $W$}

For a planar interface, the macroscopic expression
(\ref{eq:flat_macro}) correctly describes the long-range asymptotics of the
self-interaction potential but has a singularity as $z\to0$. As shown in
Ref.~\cite{Beltukov-nonperturbative-macroscopic-theory-2025}, the influence of
the short-range part of the interface potential on envelope-function states
can be incorporated into generalized boundary conditions through the surface
parameter $W$. The coefficients $q_1$ and $q_2$ determine the long-range
Coulomb tails, whereas $W$ characterizes the additional contribution from the
microscopic interface region.

If the self-interaction potential $U_{\rm self}(z)$ reaches its macroscopic
values (\ref{eq:flat_macro}) for $|z| > d$, the surface parameter $W$ can be
defined as~\cite{Beltukov-nonperturbative-macroscopic-theory-2025}
\begin{equation}
    \label{eq:W_flat}
    W = \int\limits_{-d}^d U_{\rm int}(z) \dd z + q_1\ln\left(\frac{d}{λ_1}\right)-q_2\ln\left(\frac{d}{λ_2}\right),
\end{equation}
where the interface part of the self-interaction potential is defined as
\begin{equation}
    U_{\rm int}(z) = U_{\rm self}(z) - V_{\rm el} Θ(-z),
\end{equation}
with $Θ(z)$ being the Heaviside function. The quantity $U_{\rm int}(z)$ has
the asymptotic behavior approaching zero,
\begin{equation}
    U_{\rm int}(z) ≃
    \begin{cases}
        q_1/z, & z < -d_{\rm min}, \\
        q_2/z, & z > d_{\rm min}
    \end{cases}
\end{equation}
starting from a certain minimum value $d_{\rm min}$ characterizing the
half-width of the interface region. An important property of the surface
parameter $W$ defined by Eq.~(\ref{eq:W_flat}) is its independence of $d$
for $d ≥ d_{\rm min}$.

The scales $λ_1$ and $λ_2$ make the arguments of the logarithms in
Eq.~(\ref{eq:W_flat}) dimensionless. For electronic states determined by the
self-interaction potential $U_{\rm self}(z)$, it is natural to choose
$λ_{1,2}$ as the characteristic spatial scales of electronic states in the
potential $q_{1,2}/z$~\cite{Beltukov-nonperturbative-macroscopic-theory-2025}:
\begin{equation}
    λ_1 = \left|\frac{\hbar^2}{m_1q_1}\right|,
    \quad
    λ_2 =\left|\frac{\hbar^2}{m_2q_2}\right|,
\end{equation}
where $m_{1,2}$ are the effective electron masses in media 1 and 2,
respectively. In our calculations, we used the effective masses $m_1=0.2m_0$
and $m_2=m_0$ (as in Ref.~\cite{Beltukov-nonperturbative-macroscopic-theory-2025}),
which give $λ_1 ≈ 6.4$ nm and $λ_2 ≈ 0.64$ nm for $ε_1=2$, $ε_2=1$,
and $λ_1 ≈ 8.9$ nm and $λ_2 ≈ 0.3$ nm for the larger dielectric contrast
$ε_1=6$, $ε_2=1$.

For the atomistic systems described in Sec.~\ref{sec:flat}, the
self-interaction potential $U_{\rm self}(z)$ varies smoothly, without a
sharply defined boundary between the interface region and the macroscopic
Coulomb asymptotics. We therefore calculated $W$ using Eq.~(\ref{eq:W_flat})
as a function of the chosen integration-region width $2d$. This allows us
to identify the characteristic width $2d_{\rm min}$ of the interface region,
beyond which $W$ remains approximately constant.

In addition to the previously considered (001) interface, interfaces in the
(011) and (111) planes were also examined. In all cases, the effective
interface $z=0$, which determines the location of the singularity in the
macroscopic asymptotics (\ref{eq:flat_macro}), was placed midway between the
last atomic plane and the next, absent one. With this convention, the
coordinates of the outermost atomic layer are $z=-a/2$, $z=-a/\sqrt{8}$,
and $z=-a/\sqrt{12}$ for the (001), (011), and (111) surfaces,
respectively.

\begin{figure}[t!]
    \centering
    \includegraphics[scale=0.85]{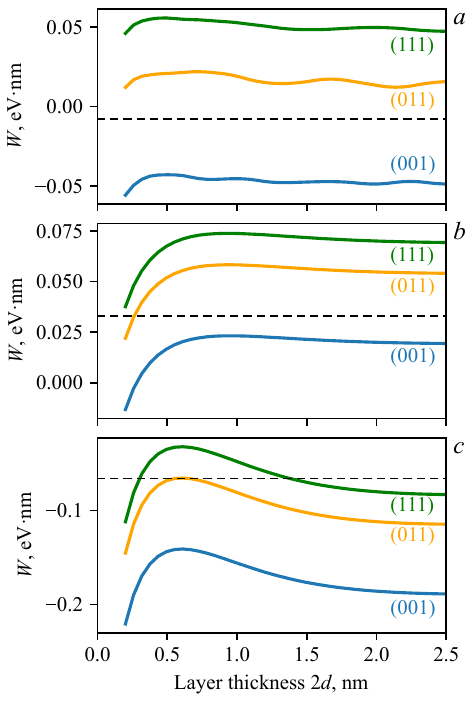}
    \caption{Surface parameter $W$ (\ref{eq:W_flat}) as a function of the layer
    width $2d$ near a planar interface between a polarizable medium and vacuum
    ($ε_2=1$) for $a=0.3$ nm: $σ=0.15$ nm, $A=1$, $ε_1=2$ (a);
    $σ=0.3$ nm, $A=1$, $ε_1=2$ (b); $σ=0.3$ nm, $A=0.2$, $ε_1=6$ (c),
    for different orientations of the surface relative to the crystal axes.
    Dashed lines show the estimate of $W$ obtained from the linear
    interpolation (\ref{eq:W_lin}).}
    \label{fig:W_flat}
\end{figure}

The dependence of $W$ on the layer width $2d$ for the three surface
orientations is shown in Fig.~\ref{fig:W_flat}. As $2d$ increases, the values
of $W$ approach constants. This confirms that the microscopic description of
the interface region can be replaced by the phenomenological surface
parameter $W$, as proposed in
Ref.~\cite{Beltukov-nonperturbative-macroscopic-theory-2025}.

In the first example, with parameters $ε_1=2$, $σ=a/2=0.15$~nm
[Fig.~\ref{fig:W_flat}(a)], $W$ becomes independent of the interface width
$2d$ for $d>d_{\rm min}≈0.2$~nm and takes the values
$W_{001}≈-0.05$~eV·nm, $W_{011}≈0.02$~eV·nm, and
$W_{111}≈0.05$~eV·nm for the (001), (011), and (111) orientations,
respectively.

In the second example, with $ε_1=2$ and $σ=a=0.3$~nm
[Fig.~\ref{fig:W_flat}(b)], $W$ becomes essentially independent of $2d$
for $d>d_{\rm min}≈0.3$~nm and takes the values
$W_{001}≈0.02$~eV·nm, $W_{011}≈0.06$~eV·nm, and
$W_{111}≈0.07$~eV·nm for the respective orientations.

In the third example, with $ε_1=6$ and $σ=a=0.3$~nm
[Fig.~\ref{fig:W_flat}(c)], $W$ becomes essentially independent of $2d$
for $d>d_{\rm min}≈0.3$~nm and takes the values
$W_{001}≈-0.18$~eV·nm, $W_{011}≈-0.1$~eV·nm, and
$W_{111}≈-0.07$~eV·nm for the respective orientations.

In all three examples, the transition to the macroscopic asymptotics occurs
for $d$ of the order of $σ$. This shows that $σ$, which sets the characteristic
atomic size in the Gaussian-charge model, also sets the characteristic spatial
scale of the interface region. It is therefore natural to compare the
calculated values of $W$ with those for a simple model of a regularized
potential. Such a potential can be constructed by linearly interpolating the
macroscopic asymptotic branches (\ref{eq:flat_macro}) in the interface region
$|z|<\sigma$~\cite{Muljarov-dielectrically-confined-excitons-1993, Muljarov-excitons-selforganized-semiconductor-1995}.
As shown in Ref.~\cite{Beltukov-nonperturbative-macroscopic-theory-2025},
this yields
\begin{equation}
    W_{\rm lin} = q_2\left(1+\ln\frac{\lambda_2}{σ}\right)-q_1\left(1+\ln\frac{\lambda_1}{σ}\right).
    \label{eq:W_lin}
\end{equation}
The resulting $W_{\rm lin}$ values are shown by dashed lines in
Fig.~\ref{fig:W_flat}. This estimate reproduces the characteristic scale
and overall dependence of $W$ on the model parameters, whereas differences
between crystallographic orientations reflect details of the microscopic
polarization response.

To apply generalized boundary conditions with a single surface parameter
$W$ to electronic states, this microscopic scale must also be separated
from the characteristic length scale of variation of the envelope wave
function. Such a separation exists in the first two examples, whereas for
$ε_1=6$ and $\sigma=0.3$ nm one has
$d_{\rm min}\simλ_2\sim0.3$ nm, so that reducing the microscopic
self-interaction potential to a single parameter $W$ becomes less controlled.
We note that the envelope-function approximation itself is not applicable to
states with characteristic spatial scales of the order of atomic dimensions.
For states whose spatial scale substantially exceeds the interface region
and the atomic size, such an effective description remains applicable.

\section{Discussion}

The main result of the analysis is the separation of macroscopic and
short-range characteristics of the dielectric response near the interface. In
the model considered, the parameter $A$ determines the long-wavelength value
of the dielectric permittivity $\varepsilon = 1 + 1/A$, whereas the parameter
$\sigma$ sets the characteristic spatial scale of nonlocality of the
polarization response. Consequently, far from the interface, at distances much
larger than $\sigma$, the self-interaction potential is determined only by the
macroscopic dielectric permittivities of the contacting media and approaches
the classical image potential. At the same time, the behavior of
$U_{\rm self}$ in the immediate vicinity of the interface is not determined by
$\varepsilon_1$ and $\varepsilon_2$ alone and depends on the spatial structure
of the microscopic polarization response.

The finiteness of the self-interaction potential at the interface in the
proposed model is associated with the finite spatial scale of polarization. In
contrast to the local macroscopic description, in which the induced charge can
be concentrated directly at a mathematically sharp interface and a $1/z$
singularity arises, here the induced charge is distributed over a region of
finite width of the order of $\sigma$. It is this spatial nonlocality that
regularizes the self-interaction potential. This mechanism is consistent with
the general conclusion of nonlocal screening models that the image potential
is substantially modified at short distances~\cite{
    Inkson-electrostatic-image-potential-1971,
    Kornyshev-image-potential-dielectric-1977,
    Kornyshev-model-nonlocal-electrostatics-1978,
    Gabovich-influence-semiconductor-dielectric-1982}.
At the same time, the present approach does not require a separately specified
smoothed profile $\varepsilon(z)$ or a transition-region width: the interface
is formed as the boundary of the polarizable system, and the characteristic
width of its electrostatic response follows from the finite microscopic
polarization scale.

The meaning of the electrostatic approximation used here should also be
clarified. Although the polarization response is considered without an
explicit frequency dependence, this does not mean that all slow mechanisms of
dielectric polarization are included. A frequency range is assumed to exist,
\begin{equation}
    \omega_{\rm ph} \ll \omega \ll \omega_{\rm el},
\end{equation}
where $\omega_{\rm ph}$ characterizes typical frequencies of crystal-lattice
rearrangement and $\omega_{\rm el}$ the characteristic frequencies of the
electronic polarization response of individual atoms. In this range, the
electronic polarization response can be regarded as practically instantaneous
on the time scale considered, while the displacements of atomic nuclei and the
associated phonon contribution to the polarization can be regarded as frozen.
Thus, effects of dynamic lattice rearrangement, including polaronic effects,
are not included in the present model. In this sense, the dielectric
permittivity $\varepsilon$ entering the model should be interpreted as the
high-frequency (electronic) dielectric permittivity $\varepsilon_\infty$. The
electrostatic character of the calculation also implies neglect of
retardation of the electromagnetic interaction on the spatial scales
considered.

Calculations for planar and spherical geometries show the same character of
the transition between microscopic and macroscopic regimes. In both cases,
the singular macroscopic dependence is replaced by a finite dependence in a
region of width of the order of $\sigma$, whereas far from the interface the
corresponding classical image potential is recovered, see
Figs.~\ref{fig:flat-self-interaction} and
\ref{fig:sphere-self-interaction}. For the spherical system, an additional
finite-size contribution $V_{\rm ch}\propto1/R$ appears, determining the
energy shift deep inside the sphere. Comparison of the planar and spherical
geometries shows that for $R\gg\sigma$, regularization of the potential in the
immediate vicinity of the interface is determined primarily by the local
microscopic polarization scale, while the geometry of the entire structure
becomes relevant on scales of the order of $R$.

The resulting separation of scales is naturally related to the effective
description of the interface through the surface parameter $W$. The
macroscopic values $\varepsilon_1$ and $\varepsilon_2$ determine the
coefficients of the Coulomb asymptotics on the two sides of the interface,
whereas $W$ characterizes the additional effect of the short-range part of the
interface potential that is absent from the step-like macroscopic
model~\cite{
    Beltukov-nonperturbative-macroscopic-theory-2025}.
As seen in Fig.~\ref{fig:W_flat}, as the integration region is increased, the
parameter $W$ approaches a constant value once the half-width of this region
exceeds a certain scale $d_{\min}$. In the examples considered,
$d_{\min}$ is of the order of $\sigma$, directly relating the surface
parameter of the effective theory to the spatial scale of microscopic
polarization.

The calculated values of $W$ are in overall agreement with the estimate
$W_{\rm lin}$ based on a linear interpolation of the macroscopic asymptotics
of the self-interaction potential between $z=-\sigma$ and $z=\sigma$.
At the same time, the values of $W$ for different crystallographic surface
orientations differ by as much as $0.05$--$0.1$~eV$\cdot$nm.

For a spherical nanocrystal of sufficiently large radius, a similar
dependence of the local surface parameter $W$ on the orientation of the
surface normal can be expected, consistent with the symmetry of the
crystal lattice. In real nanocrystals, surface reconstruction and changes
in the local polarizability of surface atoms may have an additional effect.

At the same time, describing the entire short-range region by a single
parameter $W$ requires a separation of scales. The characteristic variation
length of the envelope wave function $\lambda$ must substantially exceed
$d_{\min}\sim\sigma$. Under the condition
\begin{equation}
    \sigma \sim d_{\min} \ll \lambda
\end{equation}
the detailed form of $U_{\rm self}$ inside the interface region is
unimportant for states whose envelope function varies on a scale
$\lambda\gg\sigma$ and can be replaced by the corresponding boundary
parameter. Conversely, if the spatial scale of the electronic wave function
becomes comparable to the width of the interface region, reduction to a single
parameter becomes less controlled. This is precisely the situation in the
example with $\varepsilon_1=6$, where $d_{\min}$ and $\lambda_2$ are of the
same order. Thus, the microscopic model makes it possible not only to
determine $W$ but also to directly estimate the range of applicability of the
effective boundary description.

The limitations of the proposed approach should also be noted. We consider a
linear electronic dielectric response in the quasistatic approximation and
assume a frozen crystal lattice, while the microscopic rearrangement of the
electron density of individual polarizable elements is specified
phenomenologically. Therefore, the model does not describe chemical bond
rearrangement at a specific interface or changes in the local polarizability
of surface atoms. In addition, the calculated $U_{\rm self}$ represents only
the polarization part of the single-particle energy. In a real semiconductor
heterostructure, the band offset must be added, and, in the presence of free or
fixed charges, also the electrostatic potential associated with band bending.
Frequency dispersion of the electronic response within the frequency range
considered and the exchange part of the self-energy are not included. Finally,
as the ratio $\sigma/a$ decreases, the discrete lattice structure becomes
important and the result begins to depend on the specific arrangement of
atoms. Therefore, the simple cubic lattice model with a Gaussian charge
density should be regarded primarily as a minimal model of spatially nonlocal
polarization rather than as an atomistic description of a specific material.

More detailed microscopic and first-principles calculations make it possible
to determine the spatially inhomogeneous dielectric response from the
electronic and atomic structure of a specific interface. Such calculations
show that changes in dielectric properties typically occur over several
atomic layers and depend substantially on the local bonding structure~\cite{
    Giustino-dielectric-discontinuity-interfaces-2003,
    Giustino-theory-atomicscale-dielectric-2005,
    Shi-atomicscale-dielectric-permittivity-2006,
    Wang-motifbased-polarization-model-2007}.
In particular, Wannier functions can provide a basis for determining the
spatial structure of localized charge distributions and their polarization
response from first principles.
The proposed approach does not replace such calculations but occupies an
intermediate position between them and macroscopic electrostatics. Instead of
a detailed electronic-structure calculation, the short-range response is
characterized by a small number of effective parameters while retaining the
explicit spatial structure of the induced charge. In this sense, $\sigma$ can
be regarded as an effective characteristic of the spatial nonlocality of the
bulk polarization response, whereas $W$ characterizes the short-range
properties of a particular interface.

The relation of the proposed electrostatic description to many-body theory is
most naturally traced within the $GW$ approximation, where the self-energy is
\begin{equation}
    \Sigma(\Vr,\Vr',t)
    =
    iG(\Vr,\Vr',t)\mathcal{W}(\Vr,\Vr',t),
\end{equation}
where $G$ is the single-particle electron Green's function and $\mathcal W$ is
the dynamically screened Coulomb interaction. A change in screening near the
interface gives rise to an interface-induced part of the self-energy and, in
particular, to the image potential~\cite{
    Charlesworth-firstprinciples-calculations-manybody-1993,
    White-dynamic-image-potential-1998,
    Arita-imagepotential-bandgap-narrowing-2001,
    Li-gw-investigation-interfaceinduced-2009}.
In the static limit, the polarization part of this correction can be
interpreted as the electrostatic interaction energy of the electron with the
charge induced by it. Within an additional local approximation, the
self-interaction potential obtained in this work corresponds to
\begin{equation}
    \Sigma_{\rm pol}(\Vr,\Vr',E)
    \simeq
    U_{\rm self}(\Vr)\,
    \delta(\Vr-\Vr').
\end{equation}
Thus, $U_{\rm self}$ should be regarded not as the full electron self-energy
but as a model local description of its quasistatic polarization part caused
by spatially inhomogeneous electronic screening near the interface.

\section{Conclusion}

In this work, a microscopic model of spatially nonlocal polarization of a
dielectric medium has been constructed, allowing the electron self-interaction
potential near an interface to be described without formally extending the
macroscopic image energy to atomic distances. The finite spatial extent of the
polarization response leads to an induced-charge distribution over a region of
finite size and thereby removes the unphysical singularity of the macroscopic
self-interaction potential directly at the interface.

The model makes it possible to separate the macroscopic and short-range
characteristics of the dielectric response. The bulk dielectric permittivities
determine the long-range Coulomb asymptotics of the self-interaction potential,
whereas the parameter $\sigma$ sets the characteristic spatial nonlocality
scale and determines the crossover to the microscopic regime near the
interface. For planar and spherical geometries, it is shown that at distances
much larger than $\sigma$ the calculated self-interaction potential approaches
the corresponding macroscopic image potential, whereas within a region of
width of the order of $\sigma$ it remains finite.

The obtained microscopic profile of the self-interaction potential also makes
it possible to determine the surface parameter $W$ entering the effective
boundary conditions for the envelope function. Numerical calculations show
that the characteristic half-width $d_{\min}$ of the interface region is of
the order of $\sigma$. Therefore, reducing the microscopic structure of the
interface to a single surface parameter is controlled when the scales are
separated, $d_{\min}\sim\sigma\ll\lambda$, where $\lambda$ is the
characteristic spatial scale of variation of the envelope wave function.

The proposed model occupies an intermediate position between macroscopic
electrostatics and detailed atomistic electronic-structure calculations. It is
not intended to describe microscopic features of a specific interface, but it
makes it possible to explicitly relate the finite spatial polarization scale
to the shape of the induced charge, regularization of the image potential, and
the effective surface parameter. Thus, the proposed approach takes the
short-range structure of the dielectric response into account without
introducing an artificial cutoff of the singularity or a prescribed smoothed
dielectric-permittivity profile.

\subsection*{Acknowledgments}
The authors thank N.A. Gippius for suggesting the Gaussian-charge model and M.M. Glazov and P.I. Arseev for fruitful discussions that helped further develop the model.

\subsection*{Funding}
This work was supported by the Russian Science Foundation, project
No.~23-12-00300-$\Pi$.

\subsection*{Conflict of interest}
The authors declare that they have no conflict of interest.

\end{document}